\documentclass[journal]{IEEEtran}

\usepackage{cite}

\usepackage[dvipsnames,x11names,table]{xcolor}
\usepackage{graphicx}
\usepackage{subcaption}
\usepackage{float}
\usepackage[font=small]{caption}

\usepackage{amsmath,amssymb,amsfonts}
\usepackage{breqn}

\usepackage{algorithmic}
\usepackage{array}
\newcolumntype{L}[1]{>{\raggedright\let\newline\\\arraybackslash\hspace{0pt}}m{#1}}
\newcolumntype{C}[1]{>{\centering\let\newline\\\arraybackslash\hspace{0pt}}m{#1}}
\newcolumntype{R}[1]{>{\raggedleft\let\newline\\\arraybackslash\hspace{0pt}}m{#1}}

\usepackage{url}
\usepackage{etoolbox}
\usepackage{hyperref}

\newif\ifdraftnotes
\draftnotestrue

\ifdraftnotes
  
  \newcommand{\meas}[1]{\textcolor{red}{\,[#1]}}
  \newcommand{\TODO}[1]{\textcolor{blue}{[TODO: #1]}}
\else
  
  \newcommand{\meas}[1]{}
  \newcommand{\TODO}[1]{}
\fi

\begin{document}

\title{A 28-nm Delay Element With a Footer Gated by a FeFET CAM Cell for Time-Domain Hamming-Distance Search}

\author{Jeries~Mattar,~\IEEEmembership{Student Member,~IEEE,}
        Noor~Adawi,
        Sally~Mishleb,
        Stefan~D\"unkel,
        Halid~Mulaosmanovic,~\IEEEmembership{Senior Member,~IEEE,}
        Gunda~Beernink,
        Sven~Beyer,~and~Nicolás~Wainstein,~\IEEEmembership{Member,~IEEE}
\thanks{J. Mattar, N. Adawi, S. Mishleb and N. Wainstein are with the Andrew and Erna Viterbi Faculty of Electrical and Computer Engineering, Technion---Israel Institute of Technology, Haifa, Israel. Corresponding author: e-mail: (nico@technion.ac.il).}
\thanks{S. D\"unkel, H. Mulaosmanovic, G. Beernink, and S. Beyer are with GlobalFoundries Fab1 LLC and Co. KG, Dresden, Germany.}
\thanks{This work was funded by the European Union within ``NextGeneration EU'', the Federal Ministry for Economic Affairs and Energy (BMWE) on the basis of a decision by the German Bundestag and by the State of Saxony with tax revenues based on the budget approved by the members of the Saxon State Parliament in the framework of ``Important Project of Common European Interest-Microelectronics and Communication Technologies'', under the project name ``EUROFOUNDRY'', and by the Uzia Galil Memorial Fund. N. Wainstein is the Robert J. Shillman Fellow.
 }
}

\maketitle
\begin{abstract}
Content-addressable memories (CAMs) accelerate nearest-neighbor search by computing the Hamming distance (HD) between a query and all stored words in parallel. A match-line voltage divides its headroom among the HD levels, whereas a time-domain CAM adds one delay step per mismatching bit. This step must stay large against delay variation, which follows the drain-current variation of ferroelectric field-effect transistors (FeFETs) when a two-FeFET CAM cell carries the stage current. This work presents a delay element (DE) in which the cell gates the footer NMOS of a current-starved inverter and carries no stage current. A two-DE chain and a 2-bit time-to-digital converter (TDC) are fabricated in 28-nm CMOS. With binary query values, the TDC returns the correct HD for all 16 combinations at a measured step of about 155~ps. With ternary query values, where 0.5 counts as half a mismatch, the chain output edges form HD levels about 65~ps apart.
\end{abstract}


\section{Introduction}

\begin{figure}[!t]
    \centering
    \begin{subfigure}{1\columnwidth}
        \centering
        \includegraphics[width=0.95\columnwidth, trim={0.1cm 0.1cm 0.1cm 0.1cm}, clip]{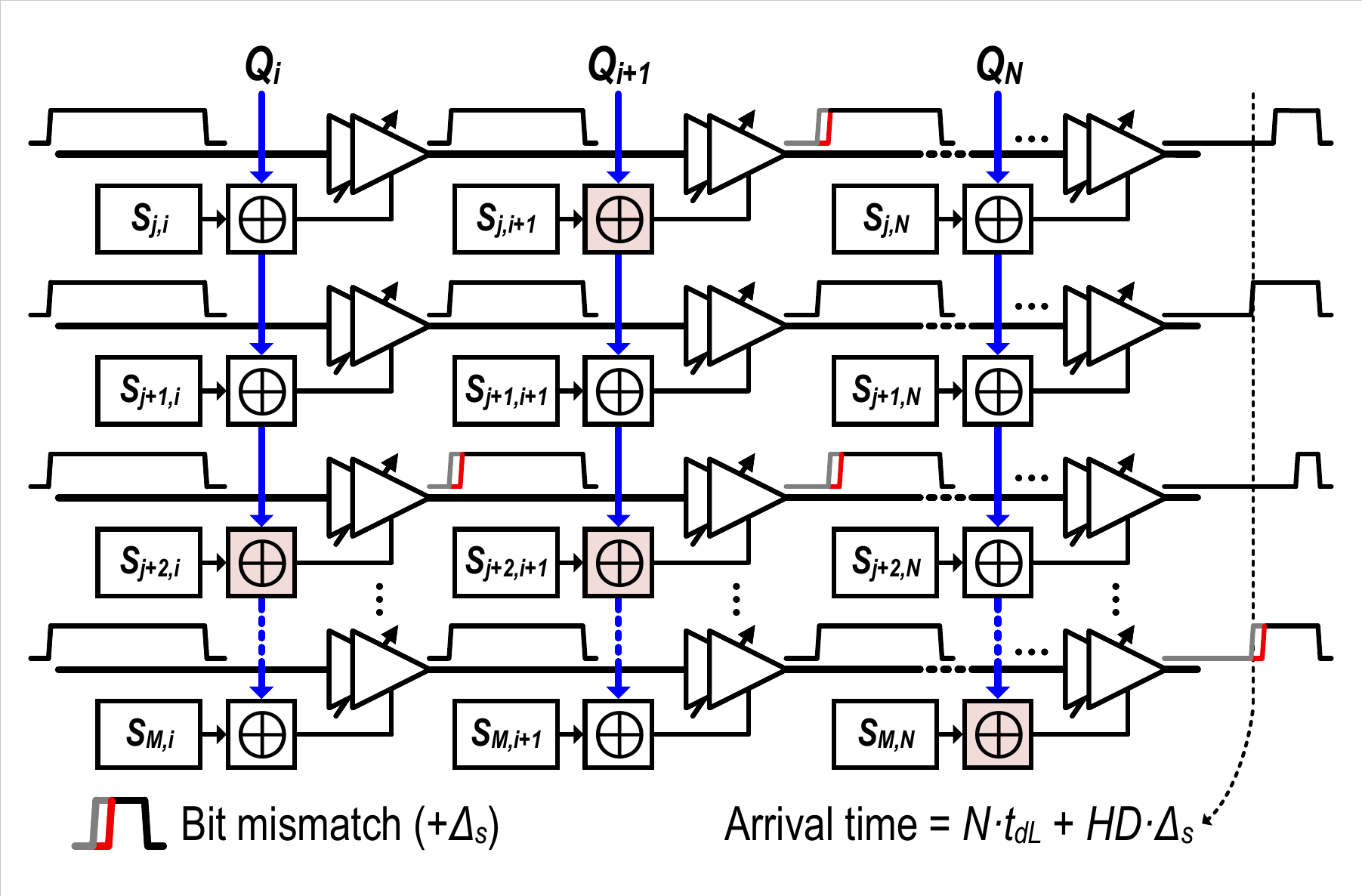}
        \vspace*{-0.5em}
        \caption{}
        \label{fig:intro:a}
    \end{subfigure}\\[0pt]
    \begin{subfigure}{1\columnwidth}
        \centering
        \includegraphics[width=0.9\columnwidth, trim={0.05cm 0.05cm 0.05cm 0.05cm}, clip]{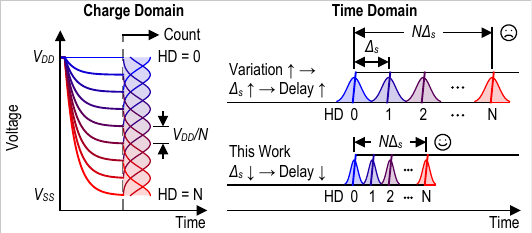}
        \vspace*{-0.5em}
        \caption{}
        \label{fig:intro:b}
    \end{subfigure}
    \caption{(a) Time-domain HD search. A stage adds $\Delta_s$ when its stored bit $S_{j,i}$ differs from the query bit $Q_i$. (b) Charge-domain levels spaced by $V_{\mathrm{DD}}/N$ at readout, and time-domain edges spaced by $\Delta_s$, where larger variation needs a larger $\Delta_s$ and a longer delay $N\Delta_s$.}
    \label{fig:intro}
\end{figure}

\IEEEPARstart{N}{earest}-neighbor search returns the stored vector closest to a query and is the backbone of few-shot learning~\cite{Ni2019}, recommendation systems~\cite{Li2026}, and retrieval-augmented generation for large language models~\cite{Tseng2024}. Content-addressable memories (CAMs) compare binary queries with all stored words in parallel, and approximate CAMs give the number of mismatching bits per word, the Hamming distance (HD). CAMs that read the HD as a match-line voltage divide the voltage headroom among the HD levels of a word. As the word grows, the spacing between adjacent HD levels shrinks, and noise and variation make the levels harder to distinguish~\cite{Wang2026hd}.

A time-domain CAM reads the HD as a delay rather than a voltage [Fig.~\ref{fig:intro}(a)]. Each delay element (DE) of a chain adds one step for a mismatching bit, so the chain delay grows with the HD and the earliest arriving pulse marks the nearest word~\cite{Ikeda1998}. Unlike the match-line voltage, the chain delay is not limited by the voltage headroom, so the step does not shrink as the word grows~\cite{Zhao2026, mattar2026}. However, every DE adds its variation to the spread of each arrival time, and adjacent HD levels stay apart as long as the step is large against that spread. A large step then lengthens every chain delay and with it the search time [Fig.~\ref{fig:intro}(b)].

Ferroelectric field-effect transistors (FeFETs) are suited for time-domain CAM due to their CMOS compatibility~\cite{Boscke2011, Trentzsch2016}, nonvolatility, and low write energy~\cite{Mikolajick2020}. Their polarization sets a low or high threshold voltage, so a FeFET pair in complementary states conducts when the query bit on its gates matches the stored bit. This two-FeFET CAM cell thus stores and compares the bit in the same devices, and in the proposed DEs of~\cite{mattar2026} it forms the footer of each current-starved inverter (CSI), in parallel with a leakage-path NMOS. The cell then carries the stage current, so the delay follows the FeFET drain-current variation, and such a chain needs a large step to keep adjacent HD levels apart.

This work presents a DE with a two-FeFET CAM cell that receives the query on the bit lines, gates the footer NMOS of a CSI, and carries no stage current. The measured step is smaller, and adjacent HD levels still stay apart [Fig.~\ref{fig:intro}(b)]. A two-DE chain and a 2-bit time-to-digital converter (TDC) are measured on a proof-of-concept (PoC) chip in 28-nm CMOS.

\section{Proposed FeFET Time-Domain Search Architecture}
\label{sec:arch}

\subsection{Array Operation}
\label{sec:arch:array}

\begin{figure}[!t]
    \centering
    \includegraphics[width=1\columnwidth, trim={0.1cm 0.1cm 0.6cm 0.1cm}, clip]{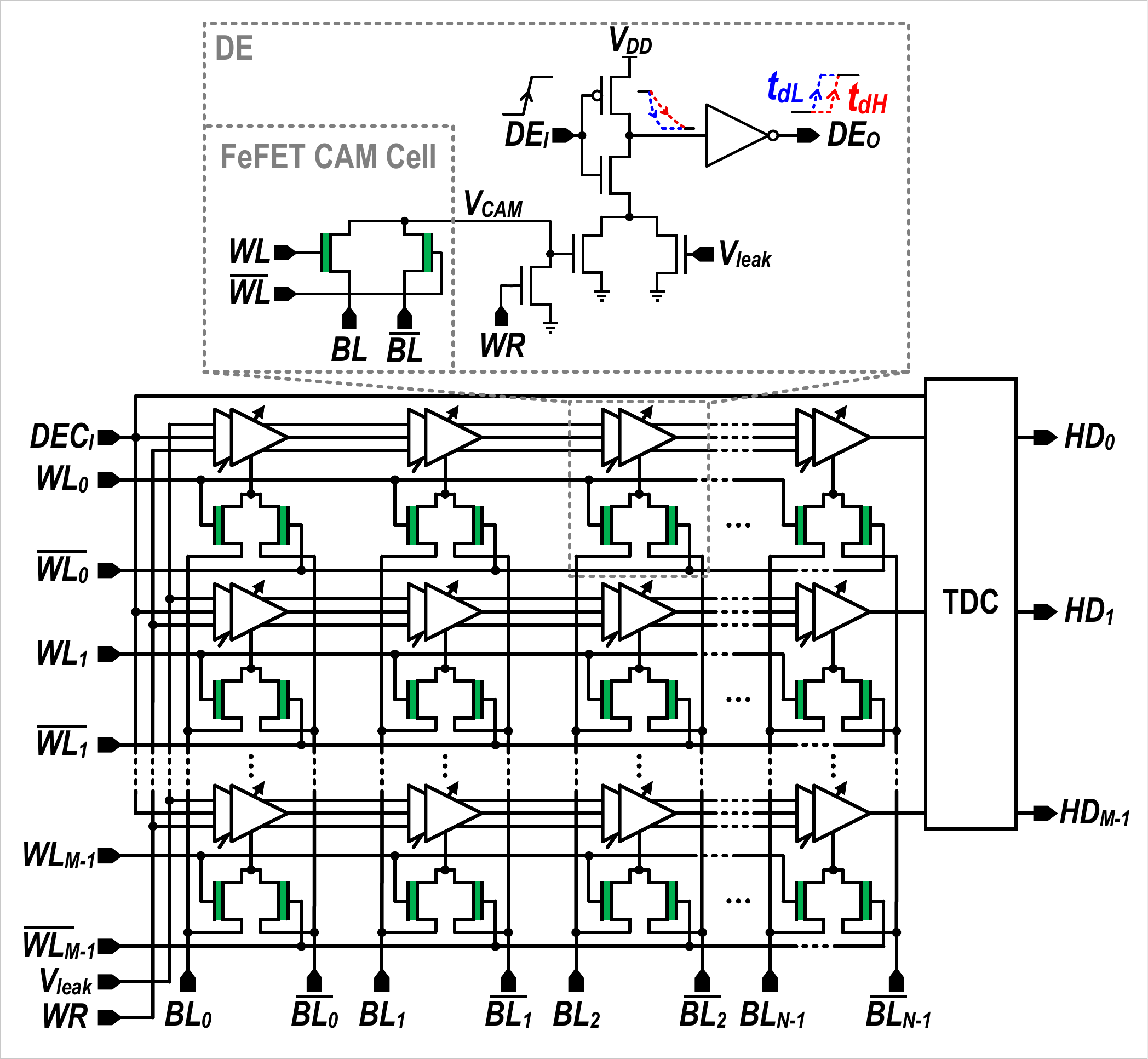}
    \caption{Proposed FeFET time-domain search architecture composed of DE chains with a TDC per row, where each DE is a CSI with a leakage-path NMOS and a parallel footer NMOS gated by a two-FeFET CAM cell, followed by an output inverter.}
    \label{fig:arch}
\end{figure}

The proposed array holds $M$ words of $N$ bits in $M$ rows, and each row is a chain of $N$ DEs followed by a TDC (Fig.~\ref{fig:arch}). The DE in row $j$ and column $i$ stores the bit $S_{j,i}$ in its two-FeFET CAM cell. A word-line pair (WL and $\overline{\mathrm{WL}}$) runs along each row, while a bit-line pair (BL and $\overline{\mathrm{BL}}$) runs along each column and carries the ternary query value $Q_i$ to every row.

In a search, $Q_i = 1$ drives BL to $V_{\mathrm{DD}}$ and $\overline{\mathrm{BL}}$ to ground ($V_{\mathrm{SS}}$), $Q_i = 0$ drives them to the opposite levels, and $Q_i = 0.5$ places both at the same level $V_{1/2}$. One input pulse then enters every chain, and each DE adds its low delay ($t_{\mathrm{dL}}$) on a match or its high delay ($t_{\mathrm{dH}}$) on a mismatch. The level $V_{1/2}$ is set so that a DE at $Q_i = 0.5$ adds an intermediate delay about half a step above $t_{\mathrm{dL}}$ and thus counts as half a mismatch in the HD. This value is the expected mismatch of an unknown query bit, which can be applied as $Q_i = 0.5$. The DE delays add along the chain, so the chain delay of row $j$ is
\begin{equation}
    t_{\mathrm{chain},j} = N\,t_{\mathrm{dL}} + \mathrm{HD}_j\,\Delta_s,
    \label{eq:chain}
\end{equation}
where $\Delta_s = t_{\mathrm{dH}} - t_{\mathrm{dL}}$ is the step per mismatch and $\mathrm{HD}_j$ is the HD of word $j$. The TDC of row $j$ then converts $t_{\mathrm{chain},j}$ into $\mathrm{HD}_j$.

\subsection{Delay Element Operation}
\label{sec:arch:de}

A rising edge at the DE input turns on the CSI input NMOS and discharges the CSI output through a footer NMOS and a leakage-path NMOS in parallel (inset of Fig.~\ref{fig:arch}). The leakage-path NMOS conducts at a gate bias ($V_{\mathrm{leak}}$), and the two FeFETs of the CAM cell connect BL and $\overline{\mathrm{BL}}$ to the footer gate ($V_{\mathrm{CAM}}$), with their gates on WL and $\overline{\mathrm{WL}}$. The cell thus receives the query on the bit lines and drives the footer gate, so the FeFETs carry no stage current.

\begin{figure}[!t]
    \centering
    \includegraphics[width=1\columnwidth, trim={0.1cm 0.1cm 0.1cm 0.1cm}, clip]{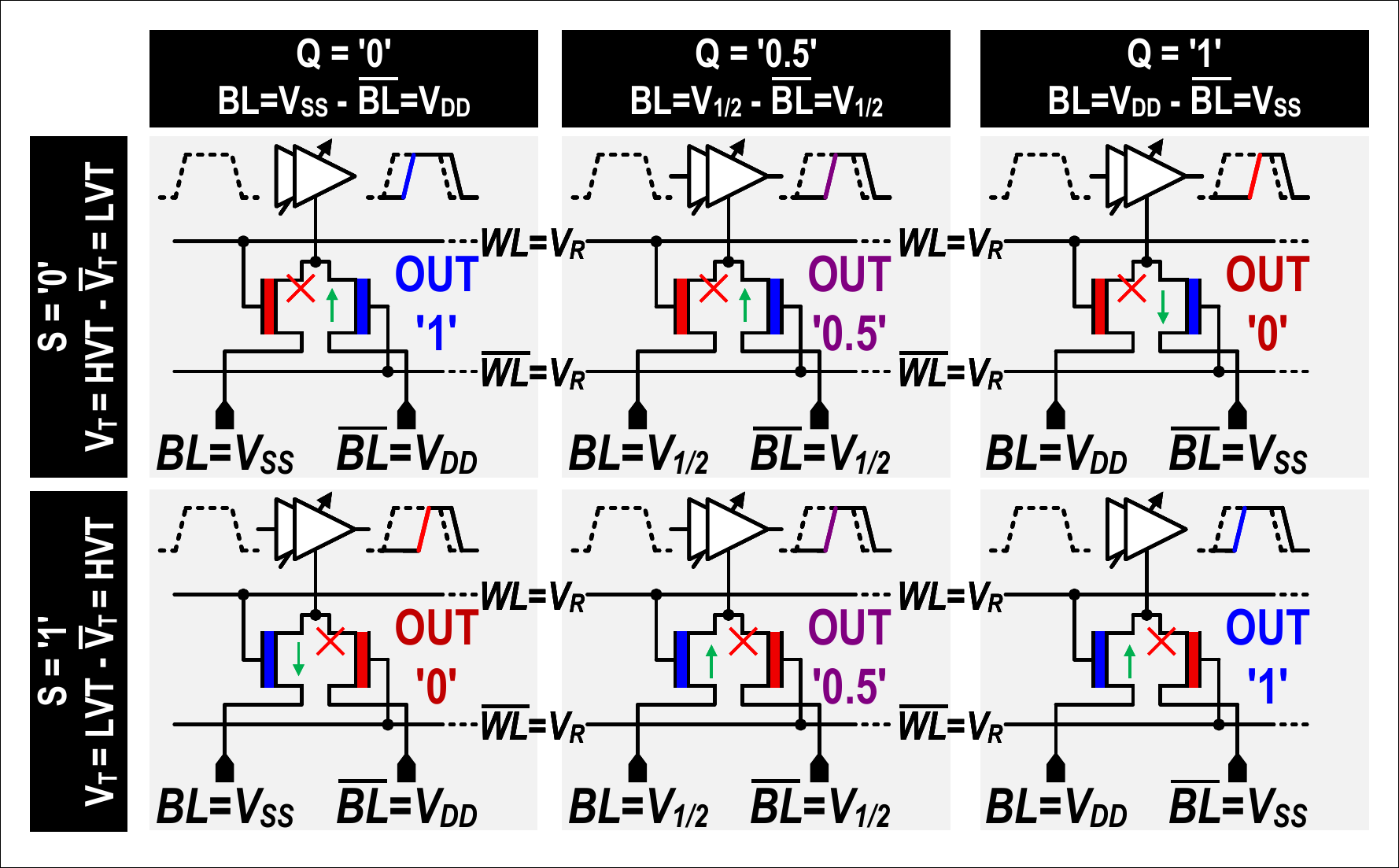}
    \caption{Truth table and DE operation for each stored bit $S$ and ternary query $Q$.}
    \label{fig:op}
\end{figure}

The two FeFETs hold complementary threshold-voltage ($V_{\mathrm{T}}$) states, and a stored bit $S_{j,i} = 1$ places the low-$V_{\mathrm{T}}$ (LVT) FeFET on BL and the high-$V_{\mathrm{T}}$ (HVT) FeFET on $\overline{\mathrm{BL}}$. A write NMOS gated by a write-enable signal (WR) holds $V_{\mathrm{CAM}}$ at $V_{\mathrm{SS}}$ while the FeFETs are written. A search turns the write NMOS off and biases WL and $\overline{\mathrm{WL}}$ at a read voltage ($V_{\mathrm{R}}$), and $V_{\mathrm{CAM}}$ then follows the XNOR of $S_{j,i}$ and $Q_i$ (Fig.~\ref{fig:op}). The LVT FeFET passes its bit-line level to $V_{\mathrm{CAM}}$ up to $V_{\mathrm{R}} - V_{\mathrm{T,LVT}}$, so
\begin{equation}
    V_{\mathrm{CAM}} \approx \min\left(V_{\mathrm{BL}},\, V_{\mathrm{R}} - V_{\mathrm{T,LVT}}\right),
    \label{eq:vcam}
\end{equation}
where $V_{\mathrm{BL}}$ is the level of the bit line on the LVT FeFET and $V_{\mathrm{T,LVT}}$ is the $V_{\mathrm{T}}$ of this FeFET with its source at $V_{\mathrm{CAM}}$.

The CSI fall delay ($t_{\mathrm{d,CSI}}$) follows from the load capacitance ($C$) at the CSI output and the effective resistance of the pull-down path as
\begin{equation}
    t_{\mathrm{d,CSI}} \propto C\left[\left(R_{\mathrm{foot}}(V_{\mathrm{CAM}}) \parallel R_{\mathrm{leak}}\right) + R_{\mathrm{N}}\right],
    \label{eq:td}
\end{equation}
where $R_{\mathrm{foot}}$, $R_{\mathrm{leak}}$, and $R_{\mathrm{N}}$ are the effective resistances of the footer, leakage-path, and CSI input NMOS, respectively. On a match, $V_{\mathrm{BL}}$ is at $V_{\mathrm{DD}}$, $V_{\mathrm{CAM}}$ settles at $V_{\mathrm{R}} - V_{\mathrm{T,LVT}}$, and the conducting footer NMOS gives $t_{\mathrm{dL}}$. On a mismatch, $V_{\mathrm{BL}}$ is at $V_{\mathrm{SS}}$, the footer NMOS is nearly off, and $R_{\mathrm{leak}}$ and $R_{\mathrm{N}}$ give $t_{\mathrm{dH}}$. At $Q_i = 0.5$, $V_{1/2}$ lies in the range where $V_{\mathrm{CAM}}$ still follows the bit line, so $V_{\mathrm{CAM}}$ settles at $V_{1/2}$ for either stored bit, and the partly conducting footer NMOS gives the intermediate delay.

The output inverter and $R_{\mathrm{N}}$ add nearly the same delay in every case, so $\Delta_s$ comes from the parallel combination in~\eqref{eq:td} and shrinks as a higher $V_{\mathrm{leak}}$ lowers $R_{\mathrm{leak}}$. The pull-down path carries no FeFET current, and the FeFET $V_{\mathrm{T}}$ reaches the delay through $V_{\mathrm{CAM}}$ alone. On a mismatch, the leakage-path NMOS sets $t_{\mathrm{dH}}$, which the HVT FeFET shortens as it leaks from the high bit line and lifts $V_{\mathrm{CAM}}$ slightly above $V_{\mathrm{SS}}$. On a match, $V_{\mathrm{T,LVT}}$ sets the footer gate level in~\eqref{eq:vcam}, so FeFET $V_{\mathrm{T}}$ variation shifts $t_{\mathrm{dL}}$ through the footer NMOS current, while a cell that carries the stage current makes $t_{\mathrm{dL}}$ follow the FeFET drain current and its spread.

\section{Measurement Results}
\label{sec:meas}

\begin{figure}[!t]
    \centering
    \begin{subfigure}[b]{0.71\columnwidth}
        \centering
        \includegraphics[width=\linewidth, trim={0.1cm 0.1cm 0.1cm 0.1cm}, clip]{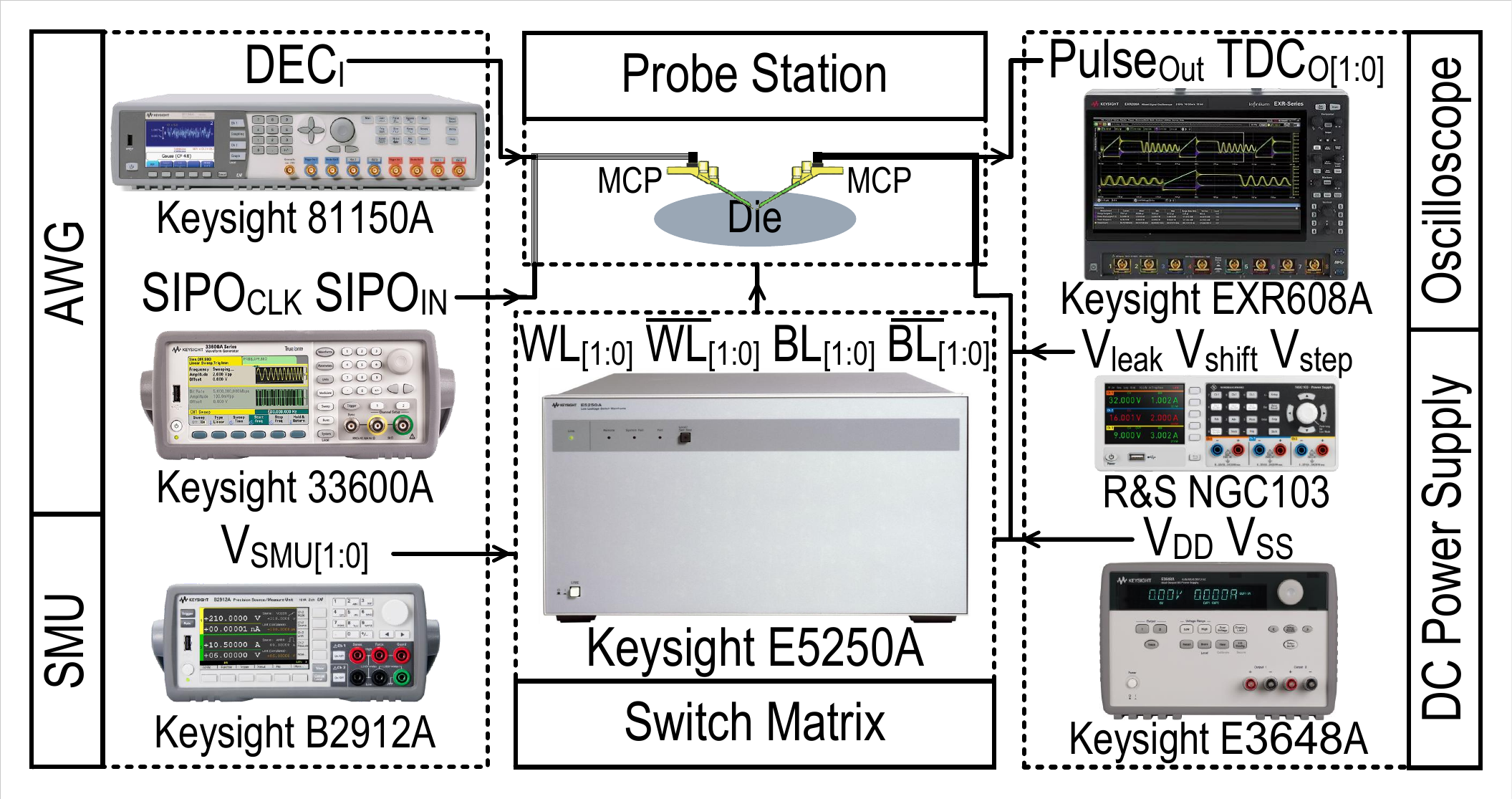}
        \caption{}
        \label{fig:chip:a}
    \end{subfigure}
    \hfill
    \begin{subfigure}[b]{0.27\columnwidth}
        \centering
        \includegraphics[width=\linewidth, trim={0.1cm 0.1cm 0.1cm 0.1cm}, clip]{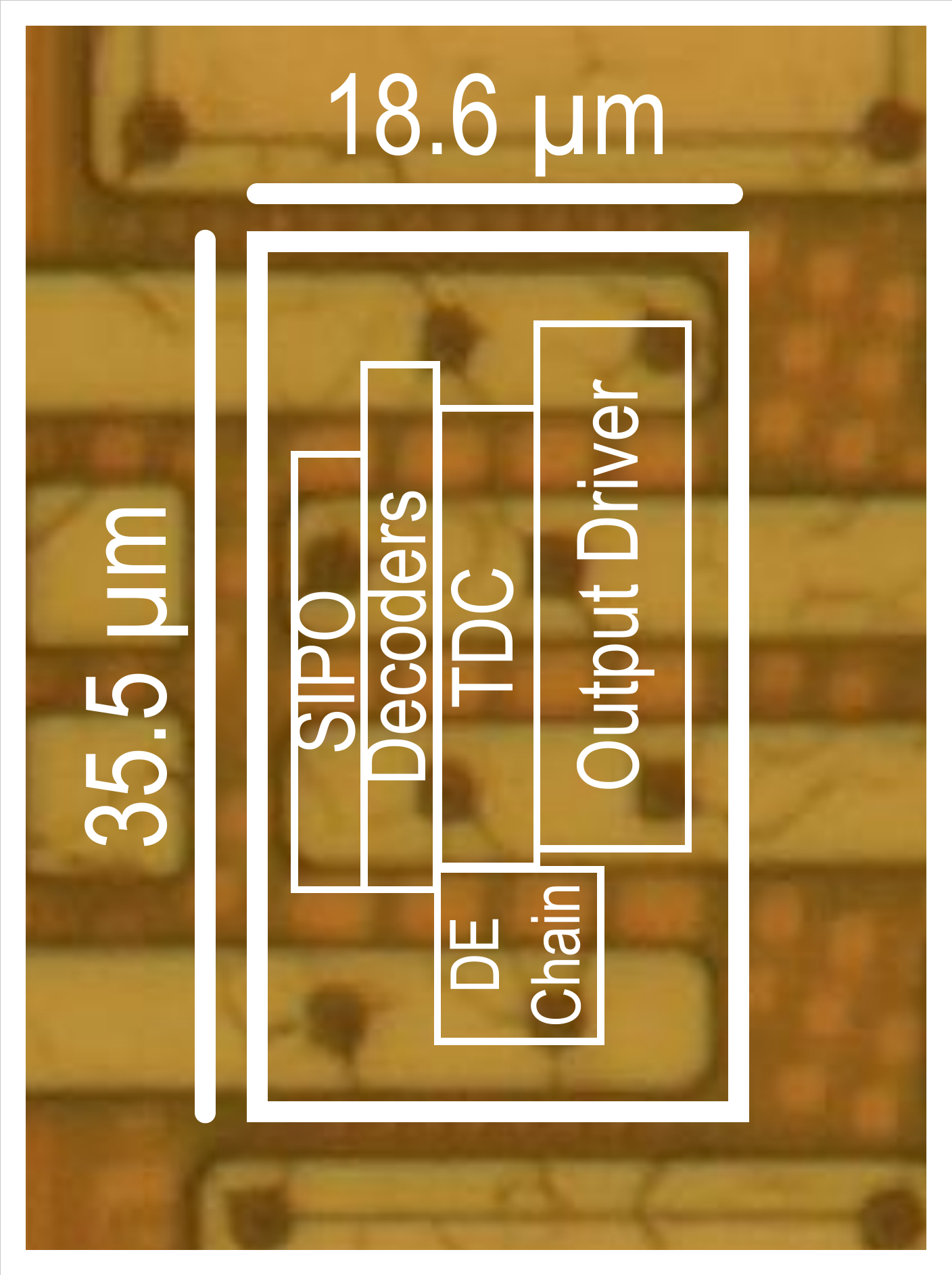}
        \caption{}
        \label{fig:chip:b}
    \end{subfigure}
    \caption{(a) Measurement setup, with the chip probed by multi-contact probes (MCPs). (b) Optical micrograph of the PoC chip with the two-DE chain, the 2-bit TDC, the SIPO register, the decoders, and the output driver.}
    \label{fig:chip}
\end{figure}

The measurement setup and the PoC chip are shown in Fig.~\ref{fig:chip}. The chip holds a two-DE chain, the 2-bit TDC, a serial-in parallel-out (SIPO) register that selects the write or search mode, and an output driver. In the setup, dc power supplies provide $V_{\mathrm{DD}}$, $V_{\mathrm{leak}}$, and the two TDC biases ($V_{\mathrm{shift}}$ and $V_{\mathrm{step}}$), while the input pulse and the SIPO clock and data are generated by arbitrary waveform generators (AWGs). The WLs and BLs are connected by a switch matrix to a source-measure unit (SMU) or to $V_{\mathrm{DD}}$ and $V_{\mathrm{SS}}$.

The SMU writes each FeFET with one WL pulse of $+4$~V for LVT or $-4$~V for HVT while all BLs are at $V_{\mathrm{SS}}$, and it sets $V_{\mathrm{R}}$ and $V_{1/2}$ in a search. The driver output and both TDC outputs are sampled by a high-speed oscilloscope. The CSI discharge in each DE delays the rising edge of the input pulse, and the driver inverts the chain output, so a longer chain delay narrows the low output pulse.

\begin{figure}[!t]
    \centering
    \begin{subfigure}[b]{0.49\columnwidth}
        \centering
        \includegraphics[width=\linewidth, height=3.25cm, keepaspectratio, trim={1cm 1.15cm 1cm 1cm}, clip]{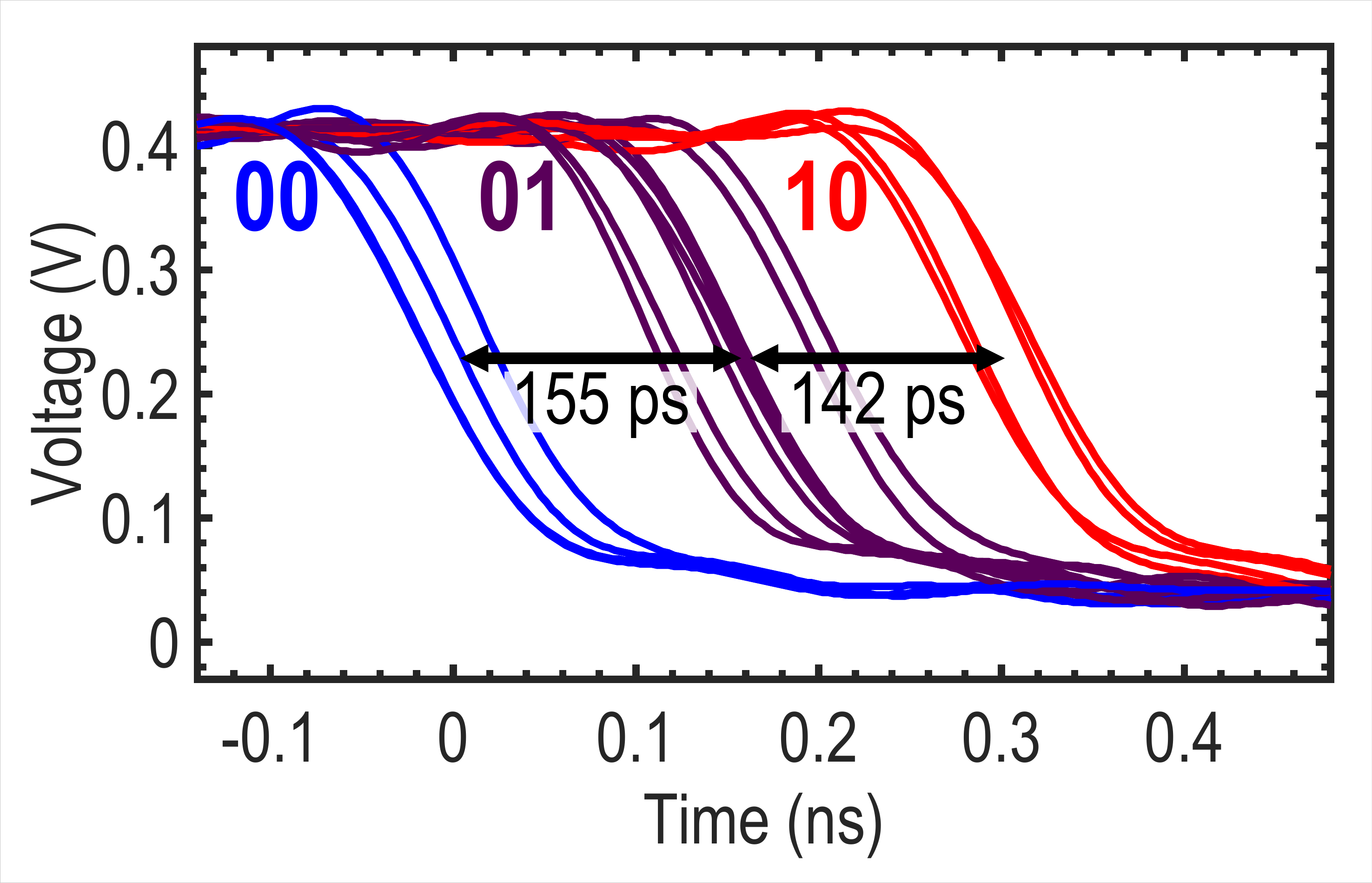}
        \vspace*{-1.2em}
        \caption{}
        \label{fig:binary:a}
    \end{subfigure}
    \hfill
    \begin{subfigure}[b]{0.49\columnwidth}
        \centering
        \includegraphics[width=\linewidth, height=2.71cm, keepaspectratio, trim={1cm 1.15cm 1cm 1cm}, clip]{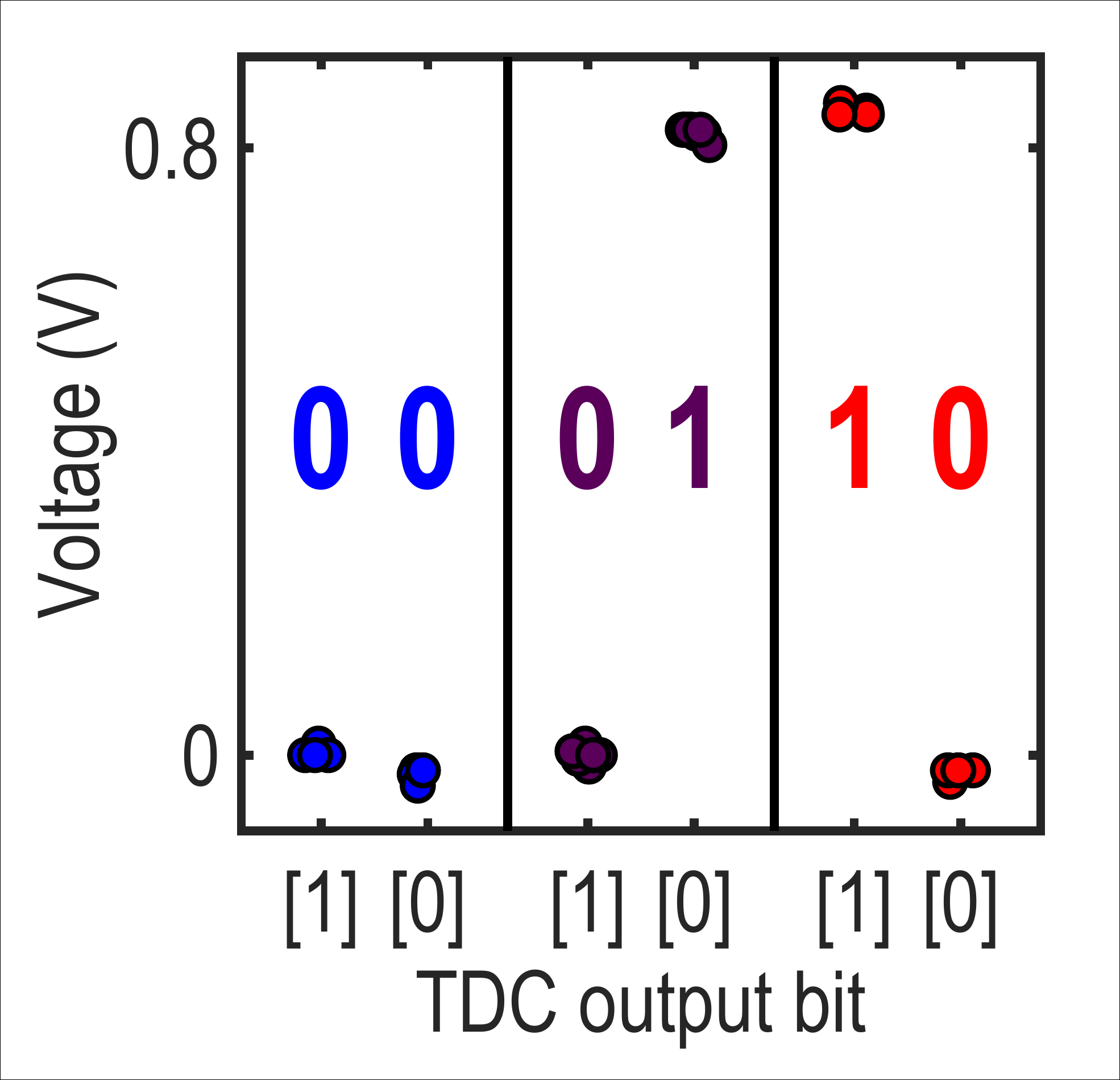}
        \vspace*{0em}
        \caption{}
        \label{fig:binary:b}
    \end{subfigure}
    \caption{Measured output edges and TDC bits of the two-DE chain with binary query values. (a) Falling edges of the 16 combinations, colored by HD. (b) TDC bits grouped by HD.}
    \label{fig:binary}
\end{figure}

Search with binary query values on the two-DE chain is validated with all 16 combinations of stored and query bits. Each stored word is written to the chain, the query is applied on the BLs, and the input pulse propagates through both DEs before the 2-bit TDC converts the chain delay into the HD. The output edges form three groups by HD with steps of 155 and 142~ps [Fig.~\ref{fig:binary}(a)], and the TDC returns 00, 01, and 10 for HD 0, 1, and 2 in all 16 combinations [Fig.~\ref{fig:binary}(b)].

\begin{figure}[!t]
    \centering
    \includegraphics[width=0.7\columnwidth, trim={0.1cm 0.1cm 0.1cm 0.1cm}, clip]{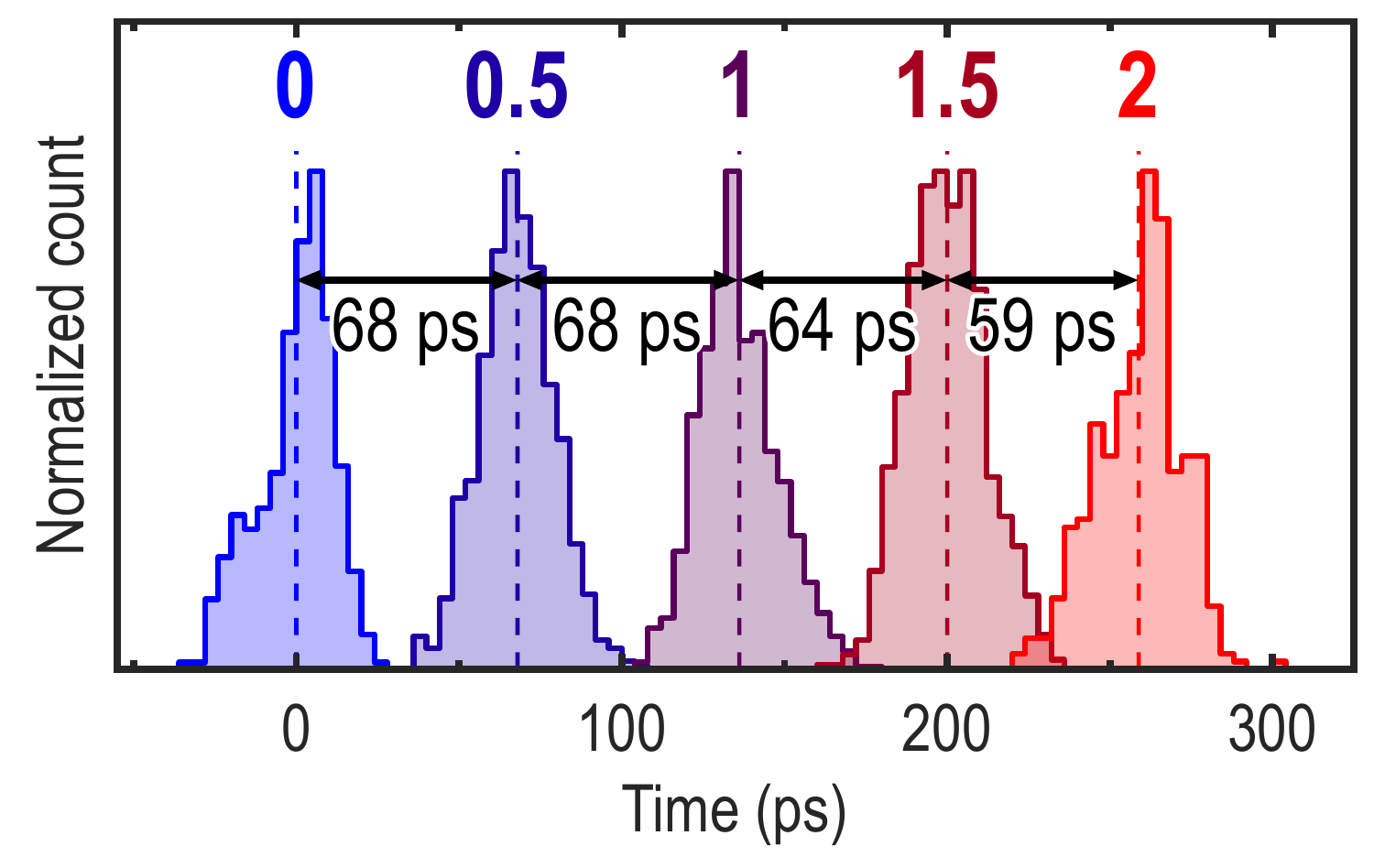}
    \caption{Measured output-edge time of the two-DE chain for 100 pulses of each of the 36 combinations of stored words and ternary query values, grouped by HD, with dashed level means.}
    \label{fig:ternary}
\end{figure}


Search with ternary query values is then measured at \mbox{$V_{\mathrm{DD}} = 0.9$~V} and at a higher $V_{\mathrm{leak}}$ than in Fig.~\ref{fig:binary}. Each of the four stored words is written once, and its nine query values are applied one at a time. For each of the 36 combinations, the oscilloscope captures 100 output pulses at 16~GSa/s, and each edge time is interpolated at 50\,\% of the output swing. Relative to the mean of the HD-0 pulses, the output-edge times form five levels for HD 0 to 2 in increments of 0.5 (Fig.~\ref{fig:ternary}). The HD-0.5 and \mbox{HD-1.5} levels lie between the integer levels, so each $Q_i = 0.5$ adds half a mismatch to the HD. Adjacent level means differ by 68, 68, 64, and 59~ps, so the HD levels are about 65~ps apart and $\Delta_s$ is about 130~ps.

The standard deviation of the output-edge time over the pulses of each level is 11 to 13~ps. Within one combination, the output-edge time varies by 6 to 10~ps rms over its 100 pulses, and the means of the combinations in one level spread by about 9~ps rms. For the 16 combinations with binary query values in Fig.~\ref{fig:ternary}, none of the 1600 pulses falls beyond the midpoints between the HD-0, HD-1, and HD-2 level means. With all five levels, 28 of the 3600 pulses fall beyond the midpoints between adjacent level means. When the chain is measured at three values of $V_{\mathrm{leak}}$ below that of Fig.~\ref{fig:ternary}, $\Delta_s$ increases monotonically to about 177~ps, as expected from~\eqref{eq:td}.

\section{Comparison With Prior Art}
\label{sec:comp}

A comparison of this work with ferroelectric and CMOS hardware that reads the HD as a delay is listed in Table~\ref{tab:comparison}, highlighting the integration level, the measured delay step, and the resolution. The FeFET time-domain search of~\cite{Yin2024} uses the same two-FeFET CAM cell and also keeps the FeFETs out of the stage current, but its measured steps exceed 0.5\,$\mu$s on a chain of discrete CMOS inverters and capacitors. The ferroelectric CAM of~\cite{Ryu2025} adds 20\,ns per HD. The search memory of~\cite{Mattausch2012} reaches a 953-ps step in 180-nm CMOS.

In 28-nm FeFETs, the drain current of the LVT state varies widely even for a small $V_{\mathrm{T}}$ variation, and a series resistor that limits the cell current strongly reduces this spread~\cite{soliman20}. In a FeFET CAM, such a resistor adds RC delay to the search~\cite{xu24}. In the proposed DE, the FeFETs drive the footer gate and carry no stage current, so the stage current flows through CMOS transistors and no series resistor is needed. On a match, the LVT FeFET still sets $V_{\mathrm{CAM}}$ in~\eqref{eq:vcam}, so the DE removes the FeFET drain current from the stage current but not the FeFET $V_{\mathrm{T}}$ variation from the delay. 

In the same process, the DE of~\cite{mattar2026} carries the stage current through the cell and uses a 1.3-ns step for XOR-based matching. In contrast, the DE of this work uses a step of about 130~ps (Fig.~\ref{fig:ternary}), and the chain output edges give a resolution of about 65~ps between adjacent HD levels with $Q_i = 0.5$ counting as half a mismatch. 

\begin{table}[!t]
    \centering
    \footnotesize
    \renewcommand{\arraystretch}{1.2}
    \setlength{\tabcolsep}{1.5pt}
    \caption{\textsc{Comparison With Delay-Based Hamming-Distance Search}}
    \label{tab:comparison}
    \begin{tabular}{L{1.7cm}C{1.30cm}C{1.30cm}C{1.30cm}C{1.30cm}C{1.30cm}}
        \textbf{Reference} & \textbf{This Work} & TCAS-I'26\newline\cite{mattar2026} & TCAD'25\newline\cite{Yin2024} & AEM'25\newline\cite{Ryu2025} & JSSC'12\newline\cite{Mattausch2012} \\ \hline\hline
        Technology (nm) & \textbf{28} & 28 & Device only & Device only & 180 \\ \hline
        Memory & \textbf{FeFET} & FeFET & FeFET & FE memcapacitor & SRAM \\ \hline
        Integration level & \textbf{Fully integrated PoC} & Fully integrated PoC & Discrete elements, DEs only & Discrete elements, DEs only & Fully integrated \\ \hline
        Measured delay step & \textbf{130~ps} & 1.3~ns\newline(XOR) & $>$0.5~\textmu s & 20~ns & 953~ps \\ \hline
        Measured resolution & \textbf{65~ps}\newline\textbf{(0.5~HD)} & 1.3~ns\newline(1~HD) & $>$0.5~\textmu s\newline(1~HD) & 20~ns\newline(1~HD) & 953~ps\newline(1~HD) \\ \hline\hline
    \end{tabular}
\end{table}

\section{Conclusion}
\label{sec:conclusion}
A FeFET DE for time-domain HD search is demonstrated in 28-nm CMOS, with the two-FeFET CAM cell driving the footer gate and carrying no stage current. On the measured two-DE chain, the 2-bit TDC returns the correct HD in all 16 binary combinations at steps of 155 and 142~ps per mismatch, compared with 1.3~ns for XOR-based matching in the earlier 28-nm DE. With ternary query values, the output edges form five HD levels from 0 to 2 in increments of 0.5, about 65~ps apart. This DE is the building block of the proposed CAM array, with $N$ DEs and a TDC in each row to read the HD of every stored word.

\section*{Acknowledgments}
The authors thank Prof. E. Yalon, Y. Keller, and I. Lipschutz for their support with the experimental measurements. 
\ifCLASSOPTIONcaptionsoff
  \newpage
\fi

\bibliographystyle{ieeetr}
\bibliography{references}

\end{document}